# Large-Scale Circulation Precursor Pathways for the Prediction of the U.S. Springtime Mesoscale Convective Systems in a Data-Driven Model

**Bo Qin[1], Yi Deng[2], Zhenyu You[3], and Shijin Yuan[1]**

[1]School of Computer Science and Technology, Tongji University, Shanghai, China.

[2]School of Earth and Atmospheric Sciences, Georgia Institute of Technology, Atlanta, GA, USA.

[3]Schiller Institute for Integrated Science and Society, Department of Earth and Environmental Sciences, Boston College, Chestnut Hill, MA, USA

Corresponding author: Shijin Yuan (yuanshijin@tongji.edu.cn)

## Key Points:

- Adding circulation history to the initial state improves day-4 forecasts of springtime mesoscale convective systems.
- Two precursor pathways lead to a western trough and an eastern ridge over the United States, favoring downstream convection.
- Data-driven model forecasts underestimate the intensification of quasi-geostrophic ascent in misses and its decay at false-alarm locations.

## Abstract

Springtime mesoscale convective systems (MCSs) bring heavy rainfall and damaging winds to the central and eastern United States, yet their timing and location remain difficult to predict several days in advance. This study investigates MCS large-scale circulation precursors and their dynamical origins using a two-stage data-driven model that forecasts atmospheric evolution from a seven-day reanalysis history and maps predicted fields to MCS activity corridors. The daily corridor hit rate exceeds the adopted 50% benchmark through day 4 (54.8%), the longest lead evaluated, providing a basis for tracing circulation precursors in successful forecasts. Input masking shows preceding circulation history adds predictive information beyond the initialization state, suggesting the value of circulation trends, phase evolution, and persistence. For day-4 forecasts, the clustering of circulation histories of well-predicted MCS cases reveal two distinct precursor pathways that converge on a western-trough/eastern-ridge (WTER) configuration over North America. In the “maintenance” pathway, synoptic-eddy vorticity forcing helps sustain a WTER pattern favoring MCS geneses. In the “propagation” pathway, downstream wave-energy dispersion followed by enhanced local baroclinic conversion helps establish a similar WTER pattern several days after initialization. These two pathways are tied to transitions between high- and low-frequency eddy regimes over the Pacific. Forecast misses and false alarms exhibit contrasting near-MCS-event changes in moisture convergence and local ascent, while quasi-geostrophic ascent diagnosed from the forecast circulation exhibits weaker intensification and decay than those diagnosed from reanalysis. These findings clarify the sources and limitations of medium-range MCS predictability, providing a transferable forecast-centered framework for investigating high-impact mesoscale phenomena.

## Plain Language Summary

Large groups of thunderstorms bring heavy rain and damaging winds to the central and eastern United States in spring. Forecasting the regions at risk several days ahead helps communities prepare, even when individual storms remain difficult to locate. We use an artificial intelligence model that takes a week of weather maps as input. On the fourth forecast day, it identifies at least one storm in the right area and at the right time in about 55% of the windows with observed storms. The preceding week provides information about how weather patterns are changing. Two sequences lead to similar conditions in successful forecasts. In one, the upper-level flow already develops a western-trough/eastern-ridge pattern over North America when the forecast is initiated. In the other, atmospheric waves from the North Pacific help establish a similar pattern several days after forecast initialization date. Both missed storms and false alarms are associated with model underestimates of changes in large-scale rising air. These findings show how large-scale circulation patterns over the ocean can provide early guidance on severe weather risk over its downstream land and why predicting rapidly changing local conditions remain challenging.

# 1 Introduction

Springtime mesoscale convective systems (MCSs) over the central and eastern United States (U.S.) can produce torrential rain, damaging winds, large hail, and tornadoes. They also contribute substantially to regional precipitation and the hydrological cycle (Feng et al., 2019; You et al., 2024; You & Deng, 2023). Beyond short-range forecasts for timely warnings of individual storms, medium-range forecasts of MCSs are essential for identifying regions at risk several days in advance and supporting preparedness. Such advance guidance depends largely on the large-scale atmospheric circulation, which organizes environments favorable for convection development. Identifying large-scale circulation precursors therefore provides a promising avenue for understanding and exploiting the medium-range predictability of MCSs.

Previous observational and modeling studies have established a physical basis for such predictability. Springtime MCSs often develop downstream of upper-level troughs, where synoptically forced ascent provides favorable conditions for convective initiation (Feng et al., 2019; Park et al., 2025). The Great Plains low-level jet (GPLLJ) often connects the large-scale circulation to local convective environments by transporting warm, moist air northward from the Gulf of America, with moisture convergence near the jet terminus and frontal lifting favoring organized convection (Song et al., 2019). The modulation of MCS-related precipitation extremes by large-scale annular-mode variability also highlights the importance of organized atmospheric circulation (Holder et al., 2026). A retrospective analysis of upper-tropospheric circulation evolution during the four days preceding MCS initiation identified five forcing patterns associated with remote forcing or local growth (You & Deng, 2023). Subsequent modeling work showed that these large-scale forcing patterns can be reproduced, although biases in fronts and low-level jets can still displace simulated MCS activity (You et al., 2024). These progresses provide important insights into the dynamical environments preceding MCS initiation. However, the extent to which the evolution of these patterns can be anticipated from earlier atmospheric conditions remains largely unexplored.

Predictive information of MCS may reside in both the instantaneous atmospheric state and its preceding evolution. For example, a slowly evolving circulation anomaly can persist for several days, whereas an initially unfavorable configuration can become favorable through downstream development of Rossby waves. In the latter case, energy dispersed from an upstream disturbance over the North Pacific can promote the growth of a new trough or ridge over North America (Chang, 1993; Wirth et al., 2018). Different antecedent circulation histories may thus lead to similar environments favorable for MCS development. This motivates the forecast-centered perspective adopted in this study: to identify coherent antecedent circulation signals in successful MCS forecasts and investigate their dynamical evolution at a lead time supported by forecast skill.

Despite this potential, convective initiation remains difficult to predict several days ahead because small initial perturbations in moist flows can grow rapidly and lead to differences in storm timing and location (Melhauser & Zhang, 2012; Zhang et al., 2007). Data-driven forecasting models offer a means of investigating the predictive information carried by larger-scale circulation. Recent advances encompass skillful medium-range atmospheric forecasts and longer-range atmosphere-ocean prediction (Bi et al., 2023; Dai et al., 2026; Lam et al., 2023; Luo et al., 2026; B. Mu et al., 2026). Although some leading data-driven weather models have limitations in representing mesoscale variability and the growth of small-amplitude perturbations (Bonavita, 2024; Selz & Craig, 2023), recent work on regional typhoon forecasting has demonstrated that artificial intelligence (AI) forecasts of large-scale circulation can provide valuable guidance for finer-scale prediction (Niu et al., 2026). Furthermore, using AI models to investigate weather and climate predictability has been advocated as a means of advancing physical understanding (M. Mu et al., 2025; Qin et al., 2024; Wang et al., 2024). Recent advances in physical attribution methods for data-driven forecasting models further demonstrate the potential of explainable AI for scientific discovery (Guo et al., 2026).

In light of these progresses, to investigate the link between large-scale forecast skill and MCS activity, a two-stage data-driven system is developed in this study, and explainable AI is adopted to identify large-scale sources of predictability. Model Stage 1 uses a seven-day history of atmospheric states to forecast circulation over the North Pacific and North America. Stage 2 maps the evolving atmospheric fields to regional MCS occurrence and activity corridors. This design allows easy integration of forecast verification, model attribution, temporal masking, precursor classification, and dynamical diagnosis, providing a framework for interpreting large-scale predictive information and its limitations. The same approach could be applied to other high-impact mesoscale phenomena whose development depends on the interaction of organized large-scale forcing with less predictable local processes.

## 2 Data and Methods

### 2.1 Atmospheric reanalysis, satellite infrared brightness temperatures, and MCS tracking

Atmospheric fields come from ERA5, the fifth-generation atmospheric reanalysis produced by the European Centre for Medium-Range Weather Forecasts (Hersbach et al., 2020). The MCS forecast analysis covers boreal spring (March-May) during 2000-2025. ERA5 fields used for forecasting are sampled every 6 hours on a $0.25^\circ \times 0.25^\circ$ grid spanning the North Pacific and North America ($15^\circ - 60^\circ N$, $120^\circ E - 60^\circ W$). The pressure-level inputs include zonal wind, meridional wind, temperature, specific humidity, and geopotential height at seven levels: 1000, 925, 850, 700, 500, 300, and 200 hPa. The domain extends upstream from the U.S. forecast region across the North Pacific and captures the subsequent evolution of disturbances over North America.

MCS activity over the central and eastern U.S. ($30^\circ - 50^\circ N$, $105^\circ W - 80^\circ W$) is identified from the NCEP/CPC merged infrared brightness temperature record (J. Janowiak et al., 2017; J. E. Janowiak et al., 2001), which provides observations at approximately 4-km resolution every 30 minutes. The tracking procedure builds on a previously established cold-cloud approach (You & Deng, 2023) but uses a single brightness temperature threshold. In each image, a cold-cloud shield is a contiguous area of at least $5 \times 10^4 \ km^2$ with infrared brightness temperatures below 241 $K$. Two shields in consecutive images belong to the same track if their overlap covers at least 50% of each shield. At mergers and splits, the tracker retains the largest linked shield to follow the dominant branch. A track qualifies as an MCS if it lasts at least 6 hours. The cloud-shield centroid gives the system’s position at each time step. The first detection of a qualifying shield within the tracking domain is used as the track initiation time.

At medium range, the large-scale circulation can indicate a region favorable for MCS activity even when the precise initiation site and track of an individual system remain uncertain. The forecast target is therefore an MCS activity corridor represented on a $0.25^{\circ} \times 0.25^{\circ}$ grid. For each track and each 6-hourly valid time, a Gaussian kernel, $K(d) = \exp(-\frac{d^2}{2\sigma^2})$, is centered on the observed cloud-shield centroid nearest in time. Here, $d$ is the horizontal distance from the centroid, and $\sigma$ (500 $km$) is the Gaussian standard deviation. Among the widths tested during model development, 500 $km$ yields the best forecast performance. When multiple systems are present, each grid point takes the largest kernel value. The field is zero when no systems are present. This transformation converts discrete track positions into gridded activity scores suitable for model training. Successive forecast corridors indicate the likely region of MCS activity and its movement. At each 6-hourly valid time, spatially separated local maxima identify candidate positions. Linking these high-scoring positions across successive forecasts yields possible candidate tracks to illustrate plausible paths within the forecast activity corridor.

## 2.2 A two-stage data-driven model for springtime MCS forecasting over the central and eastern U.S.

The two-stage forecast system separates prediction of the atmospheric environment from the mapping of MCS activity within it (Fig. 1a). Stage 1 predicts atmospheric fields over the North Pacific and North America. Stage 2 uses those fields to predict the MCS corridor over the smaller U.S. target region. This separation reflects the different physical and statistical characteristics of the continuous atmospheric state and intermittent MCS activity. It also allows the intermediate atmospheric forecasts to be verified against ERA5 independently of the corridor forecasts.

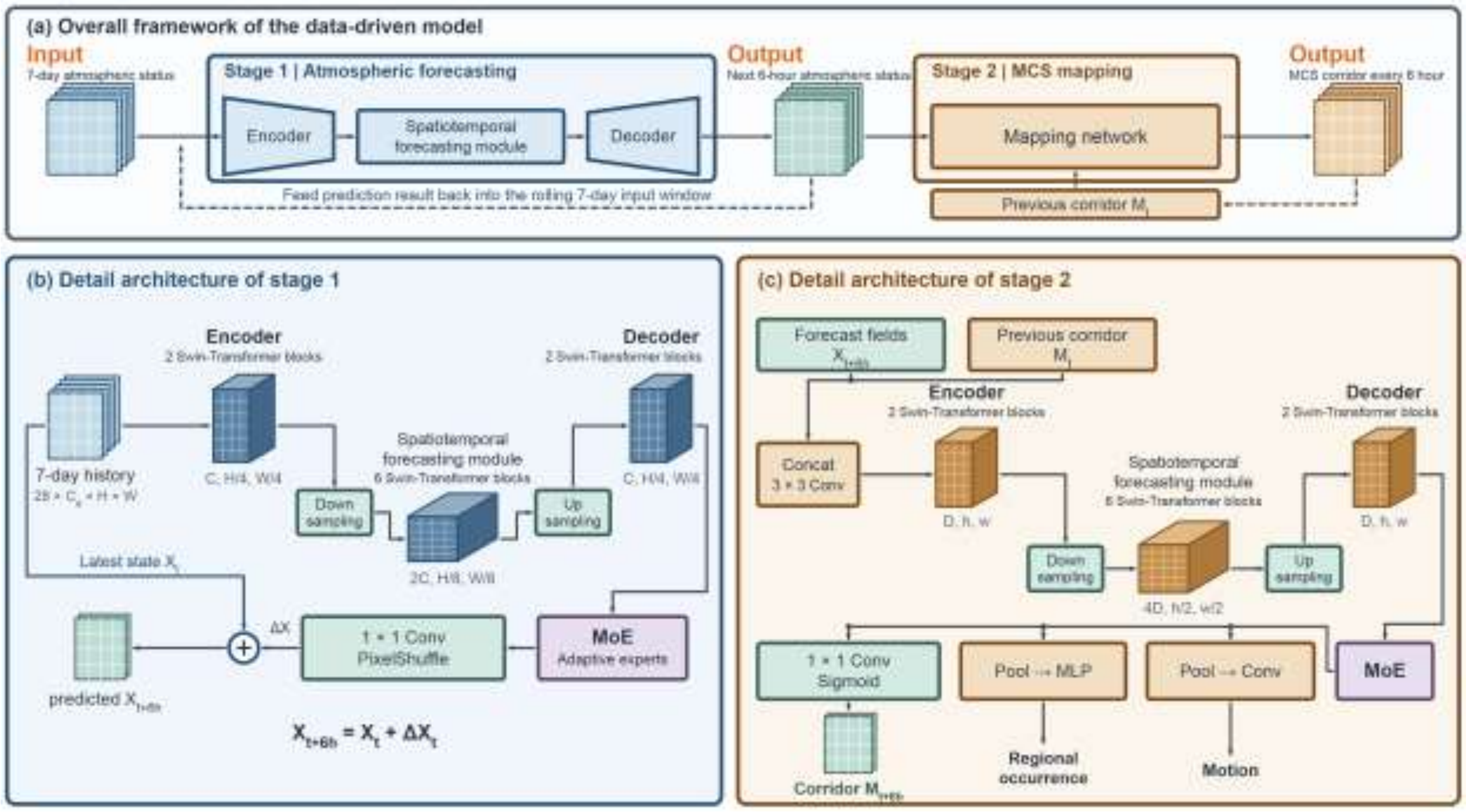

**Figure** 1**. Two-stage data-driven forecast system for springtime MCS activity.** (a) Overall framework: Stage 1 predicts the atmospheric state at 6-hour intervals from a rolling seven-day history, and Stage 2 maps the forecast atmospheric state and preceding MCS corridor to the next corridor. Both outputs are fed back into their respective input sequences for subsequent forecasts. (b) Stage 1 architecture: an encoder, spatiotemporal forecasting module, decoder, mixture-of-experts (MoE) layer, and pixel-shuffle projection predict a 6-hour atmospheric increment, which is added to the latest atmospheric state. (c) Stage 2 architecture: an analogous encoder-decoder and MoE network combines the forecast fields and preceding corridor and produces three outputs for the MCS activity corridor, regional occurrence, and motion.

Stage 1 (Fig. 1b) takes 28 atmospheric states as input, sampled at 6-hour intervals from 162 hours before initialization to initialization. The seven-day history is designed to retain information about the persistence, propagation, and amplitude changes of synoptic disturbances over the upstream domain. The training sample includes all days with complete input and forecast windows, regardless of whether an MCS occurs during the forecast period. The encoder extracts features from this history, and downsampling reduces the cost of processing the full domain. Inspired by the hierarchical Swin Transformer design (Liu et al., 2021), the forecasting module uses Swin Transformer blocks to apply self-attention within local windows. Across successive blocks, information is exchanged over progressively larger regions, allowing the model to represent relationships between distant circulation features. The decoder restores spatial detail. A mixture-of-experts (MoE) layer dynamically weights different expert transformations according to the evolving forecast state (Shazeer et al., 2017). This adaptive design is intended to better accommodate different circulation regimes and mitigate error accumulation during autoregressive forecasting. A final projection followed by a pixel-shuffle operation returns the predicted 6-hour increment to the atmospheric grid (Shi et al., 2016). Adding the increment to the latest state yields the next forecast. The new state enters the rolling input window as the oldest state drops out. The forecast advances in 6-hour steps through 96 hours without using subsequent reanalysis fields.

Stage 2 (Fig. 1c) maps each forecast atmospheric state to an MCS corridor. It uses an encoder and decoder analogous to those of Stage 1 but operates on the smaller U.S. grid. Swin Transformer blocks process features at multiple resolutions, and skip connections carry spatial detail from the encoder to the decoder, as in U-Net (Ronneberger et al., 2015). The network combines the forecast atmospheric fields with the corridor from the preceding time step. A spatial output head produces the gridded corridor, while two auxiliary heads estimate regional occurrence and motion. Conditioning on the previous corridor allows the model to represent the continuity and movement of organized convection. The initial corridor is derived solely from satellite observations available at initialization. Each subsequent step uses the preceding forecast corridor.

The data are partitioned into training (2000-2020), validation (2021-2022), and test (2023-2025) periods. Stage 1 training begins with single-step prediction and extends to multistep forecasts. Its loss (Eq. (1)) is the mean squared error ($MSE$) between the forecast atmospheric fields $X$ and observed atmospheric fields $\hat{X}$ over the full domain. Stage 2 learns from successive atmospheric forecasts produced by the fixed Stage 1 model. Its loss (Eq. (2)) is based on the $MSE$ between forecasted corridors $S$ and observed MCS activity $\hat{S}$ with penalties for regional occurrence ($L_{\mathrm{occ}}$) and motion ($L_{\mathrm{mot}}$).

$$L_1 = MSE\left(\hat{X}, X\right) \tag{1}$$

$$L_2 = MSE\left(\hat{S}, S\right) + 0.05L_{\mathrm{occ}} + 0.02L_{\mathrm{mot}} \tag{2}$$

The occurrence loss $L_{\mathrm{occ}}$ is the binary cross-entropy between the predicted regional occurrence probability and the observed presence or absence of an MCS. The motion loss $L_{\mathrm{mot}}$ measures errors in eastward displacement, northward displacement, and signed turning. The two penalty terms receive small, fixed weights so that training emphasizes the primary corridor-mapping task.

### 2.3 Precursor identification using integrated gradients and spatiotemporal clustering

Integrated gradients (IG) (Sundararajan et al., 2017) quantify the contributions of antecedent atmospheric conditions to the predicted MCS corridor through both model stages. Let $\mathbf{X}$ denote the actual seven-day ERA5 input sequence and $\mathbf{X}^{\mathrm{clim}}$ the corresponding seven-day sequence of climatological fields calculated over the training period (2000-2020) and used as the baseline. Let $F$ denote the scalar-valued forecast function that maps the input atmospheric sequence, through both stages of the autoregressive model, to the mean predicted MCS corridor activity score over a specified region and at the effective forecast horizon. The attribution of input feature $i$ is defined as

$$\mathrm{IG}_i(\mathbf{X}; \mathbf{X}^{\mathrm{clim}}) = (X_i - X_i^{\mathrm{clim}}) \int_0^1 \frac{\partial F(\mathbf{X}_\alpha)}{\partial X_{\alpha,i}} \mathrm{d}\alpha \tag{3}$$

where $\mathbf{X}_\alpha = \mathbf{X}^{\mathrm{clim}} + \alpha(\mathbf{X} - \mathbf{X}^{\mathrm{clim}})$ is the interpolated atmospheric sequence, with $\alpha$ ranging from 0 to 1, and $X_i - X_i^{\mathrm{clim}}$ is the departure of feature $i$ from its climatological value. Each feature corresponds to a physical variable at a specific pressure level, grid point, and input time.

Gradients are integrated along the interpolation path in input space, and the path-averaged gradient is multiplied by the corresponding input anomaly.

The climatological baseline provides a physically interpretable reference state. The resulting signed attributions quantify contributions to the difference between the actual and climatology-driven forecast outputs, accounting for both the amplitude of atmospheric anomalies and the model response along the interpolation path. This choice focuses the analysis on case-specific atmospheric anomalies and provides a consistent physical reference for subsequent anomaly-based clustering.

IG is applied to all cases in the validation and test periods that are well predicted at the effective forecast horizon. For variable ranking, the scalar target is the mean predicted corridor score in a track-centered region; for the temporal and longitude-time analyses, it is the domain-mean corridor score at the same effective forecast horizon. Absolute attribution values are aggregated over space and time to rank variables by the magnitude of their contributions to the selected forecast output difference. Taking absolute values avoids cancellation between positive and negative contributions and identifies influential features irrespective of the direction of their effects. For an individual variable, the daily share of total absolute attribution identifies the input days receiving the largest contributions. Longitude-time (Hovmöller) diagrams show the distribution of absolute attribution across longitude within selected latitude bands, normalized separately at each input time. They identify geographically distinct patterns of attribution across successful forecasts. The variable ranking guides the choice of circulation fields for clustering, and the distinct geographical attribution patterns inform the choice of the number of clusters.

The atmospheric variables with large attribution contributions are selected for spatiotemporal clustering. For each well-predicted case, the selected fields at their available pressure levels over the North Pacific and North America ($15^\circ - 60^\circ N, 120^\circ E - 60^\circ W$) are analyzed at all 28 six-hourly times in the input week. The fields are expressed as anomalies relative to the 2000-2020 climatology and normalized separately at each pressure level so that levels with larger anomaly amplitudes do not dominate the clustering. K-means clustering groups cases according to the spatiotemporal evolution of these anomalies, with the number of clusters informed by the geographical attribution patterns.

Clustering uses only the seven-day atmospheric input sequences ending at initialization for cases that are well predicted at the effective forecast horizon. After group membership has been determined from the input sequences, subsequent ERA5 fields are composited through the effective horizon without entering the clustering. Conditioning on successful corridor forecasts targets large-scale precursor patterns associated with successful regional activity prediction, while allowing for uncertainty in individual storm trajectories.

## 2.4 Experimental design

The experimental design centers on identifying large-scale circulation precursors and their dynamical origins. First, atmospheric forecast errors, regional MCS occurrence, and spatial agreement between forecast corridors and observed tracks are evaluated. The daily corridor hit rate (DCHR) provides the criterion for determining the effective forecast horizon. Temporal masking assesses the forecast value of preceding atmospheric information. At the effective horizon established by verification, attribution-guided clustering identifies precursor pathways in well-predicted cases, and dynamical diagnostics trace their evolution. Complementary comparisons with reanalysis characterize the environmental changes associated with misses and false alarms.

### 2.4.1 Forecast verification and input-history sensitivity

Forecast skill is evaluated for regional MCS occurrence and corridor placement using 1855 spring forecast windows from the validation and test periods. Stage 1 atmospheric forecasts are compared with ERA5 using root-mean-square error ($RMSE$) at each lead time, with persistence of the initial state as the reference. For Stage 2, regional occurrence is evaluated using hits ($H$), misses ($M$), and false alarms ($F$). These counts determine the probability of detection (POD), $\frac{H}{H+M}$; false-alarm ratio (FAR), $\frac{F}{H+F}$; and critical success index (CSI), $\frac{H}{H+M+F}$. Correct rejections are recorded separately.

The above metrics assess regional MCS occurrence without requiring accurate spatial placement. DCHR additionally accounts for location: it is the fraction of windows with observed MCS activity on a given forecast day that contain at least one spatial match at the correct time. At each 6-hourly valid time, forecast objects are formed from grid cells with a Stage 2 corridor score of at least 0.5. A disk with a 300-km radius around each observed track position defines the allowed positional uncertainty for this medium-range forecast. Forecast objects and observed disks are paired one-to-one at the same valid time. A hit requires the forecast center to lie within 300 $km$ of the observed center and the observed center to lie within the forecast object. The daily rate is given by

$$\mathrm{DCHR}(d) = \frac{\sum_i H_{\mathrm{i}}(d)}{\sum_i O_{\mathrm{i}}(d)} \times 100\% \tag{4}$$

For window $i$ and forecast day $d$, $O_i(d)$ equals 1 if an MCS is observed that day, and $H_i(d)$ equals 1 if at least one forecast-observation pair satisfies the specified spatial criteria at the same valid time. Otherwise, the corresponding indicator is zero. Each window counts at most once. DCHR is defined for days with at least one observed-positive window. The effective horizon is the last consecutive forecast day from day 1 for which DCHR remains at or above the adopted 50% benchmark, within the evaluated forecast range.

To assess the contribution of preceding circulation information beyond the initialization state, the earlier atmospheric inputs are replaced with the 2000-2020 daily climatology. The experiments retain either the initialization state alone or the most recent one, three, or five days. The full seven-day history serves as the reference. A separate control fills all 28 input times with copies of the initialization state, removing the observed temporal evolution. At the effective horizon of the full-input forecast, DCHR is compared across configurations using the same windows with observed activity and the same model weights. This intervention measures the sensitivity of the trained forecast system to its observed input history.

### 2.4.2 Precursor evolution and forecast-error diagnosis

For the physical analysis, 780 forecast windows are sampled across the 26 springs during 2000-2025, with 30 windows per year (10 each in March, April, and May), to promote balanced representation of individual years. The sample spans the training, validation, and test periods and is used for retrospective physical analysis rather than independent forecast verification. A window is classified as well predicted if at least one MCS corridor satisfies the spatial and temporal matching criteria on the forecast day corresponding to the effective horizon. Misses and false alarms are identified using the same matching criteria. Integrated gradients guide the selection of circulation variables and the number of clusters for the analysis of well-predicted cases. Synoptic-eddy vorticity forcing, ageostrophic geopotential flux convergence, and baroclinic conversion are examined to distinguish the maintenance and development of the precursor circulations. The North Pacific Oscillation (NPO, (Linkin & Nigam, 2008; Sung et al., 2022)) index, low-pass filtered with a 10-day cutoff, tracks low-frequency circulation variability. The northern baroclinic annular mode (NBAM, (Thompson & Li, 2015)) reflects variations in synoptic eddy activity. To quantify this activity regionally, high-frequency eddy kinetic energy (HF EKE) is calculated from 2-8-day bandpass-filtered ERA5 winds and averaged over the North Pacific ($20^{\circ} - 70^{\circ}N, 150^{\circ}E - 125^{\circ}W$) using area and pressure-thickness weights.

Misses and false alarms are first screened by calculating the cosine similarity between each antecedent circulation history and each of the two precursor patterns (C1 and C2) identified in well-predicted cases. A case is considered similar to a successful precursor if its cosine similarity with either pattern is at least 0.5. The remaining cases are composited in a local reference frame at −24, −6, and 0 h to characterize the evolution of moisture transport, moisture-flux convergence, ascent, and convective available potential energy (CAPE). The reference is centered on observed activity for misses and on the forecast corridor for false alarms. The local environmental composites use the native ERA5 pressure vertical velocity at 500 hPa. Paired time series of 500-hPa quasi-geostrophic (QG) ascent diagnosed from ERA5 and forecast geopotential height fields are additionally examined for both successful pathways and the miss and false-alarm groups to characterize differences in balanced vertical-motion evolution associated with forecast outcomes.

# 3 Results

## 3.1 Forecast skill and predictive information in circulation histories

Stage 1 forecasts the atmospheric environment that Stage 2 uses to locate MCS activity corridors. At 96 h, Stage 1 yields lower root-mean-square errors ($RMSE$) than persistence for all ten representative fields shown in both domains (Fig. 2a-2j). For example, the 96-hour $RMSE$ of 850-hPa temperature over North America is 3.76 $K$ for the model and 6.99 $K$ for persistence. This atmospheric forecast skill provides the basis for the Stage 2 corridor forecasts. Across the 1855 validation and test windows, Stage 2 detects 85.2% of observed day-4 regional MCS occurrences, with a FAR of 17.1% and a CSI of 72.4% (Fig. 2k and 2m). These scores characterize regional occurrence detection, separately from spatial corridor placement.

Locating MCS activity is more demanding than predicting its occurrence somewhere within the target region. A DCHR hit requires a forecast-observation match within 300 $km$ at the same valid time, with the observed center also lying inside the forecast object. DCHR declines from 90.5% on day 1 to 83.3%, 69.2%, and 54.8% on days 2-4, respectively (Fig. 2l). It remains above the adopted 50% benchmark through day 4, the longest lead evaluated. Day 4 is therefore selected for subsequent precursor identification and physical diagnosis. In the five selected day-4 forecasts (Fig. 2o-2s), observed tracks pass through regions of high forecast activity even when individual candidate paths diverge. The difference between the regional detection rate and DCHR illustrates the additional challenge of predicting the location and timing of MCS activity. It motivates the identification of large-scale circulation precursors that constrain the regional activity corridor several days in advance.

The input-masking experiment tests whether preceding circulation information adds forecast value beyond the state at initialization. Day-4 DCHR decreases from 54.8% with the full seven-day history to 35.0% when only the initialization state is retained (Fig. 2n). The trained model thus benefits from access to the preceding circulation history. The added value of the history may reflect information about the persistence, propagation, and amplitude evolution of the flow that is distributed across several input states. This result motivates the search for recurring spatiotemporal patterns preceding well-predicted MCS events.

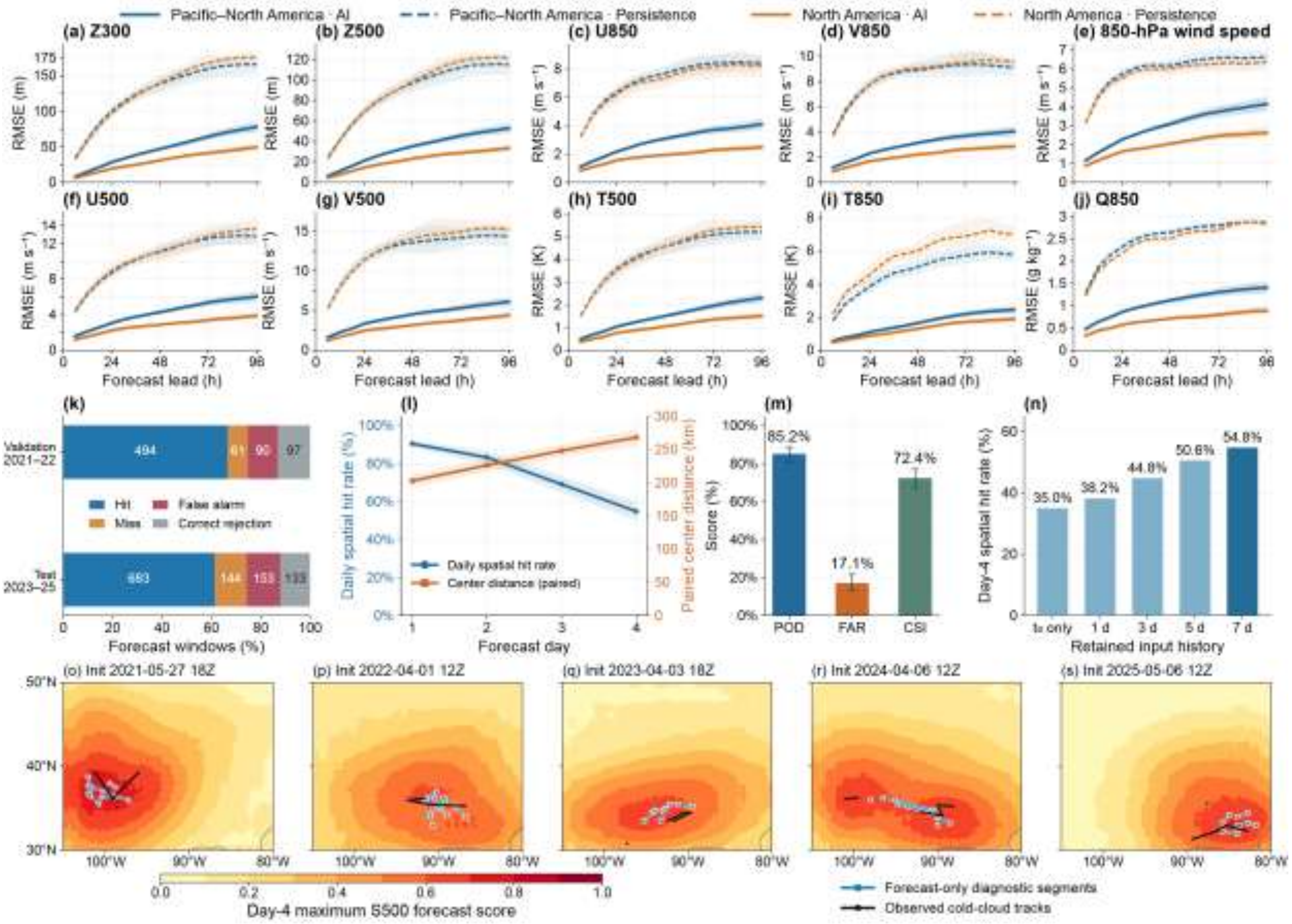

**Figure** 2**. Verification of the atmospheric forecasts and MCS activity corridors.** (a-j) Model and persistence $RMSE$ over the Pacific-North America domain and North America. (k) Regional forecast outcomes in the validation and test periods. (l) Daily corridor hit rate and mean center distance for paired objects. (m) Day-4 regional occurrence scores. Shaded bands around the curves denote the 95% confidence intervals. (n) Day-4 corridor hit rates for different lengths of retained atmospheric history. (o-s) Five examples of successful day-4 corridor forecasts, one per year during 2021-2025. Shading shows the maximum forecast corridor score; blue segments and black lines indicate forecast candidate paths and observed tracks, respectively.

Across all well-predicted cases in the validation and test periods, geopotential height dominates the pressure-level attribution ranking, with the largest contributions at 700 and 500 hPa (Fig. 3a). The prominence of the mass field is physically consistent with the role of large-scale troughs, ridges, and the associated divergence and vertical motions in organizing the environments favorable for springtime MCSs. For 500-hPa geopotential height, the final input day accounts for 84.1% of absolute attribution, compared with 15.9% for the preceding six days combined (Fig. 3b). Clustering separates these successful forecasts into two groups. The longitude-time sections show that relative attribution is concentrated predominantly over the North Pacific in one group and over North America in the other (Figs. 3c and 3d). These patterns indicate distinct geographical concentrations of model attribution; the within-time normalization emphasizes relative spatial importance rather than the absolute magnitude of attribution across days. The variable ranking motivates the selection of geopotential height at all seven pressure levels, and the two geographical attribution patterns motivate the use of two clusters in the subsequent K-means analysis of circulation histories.

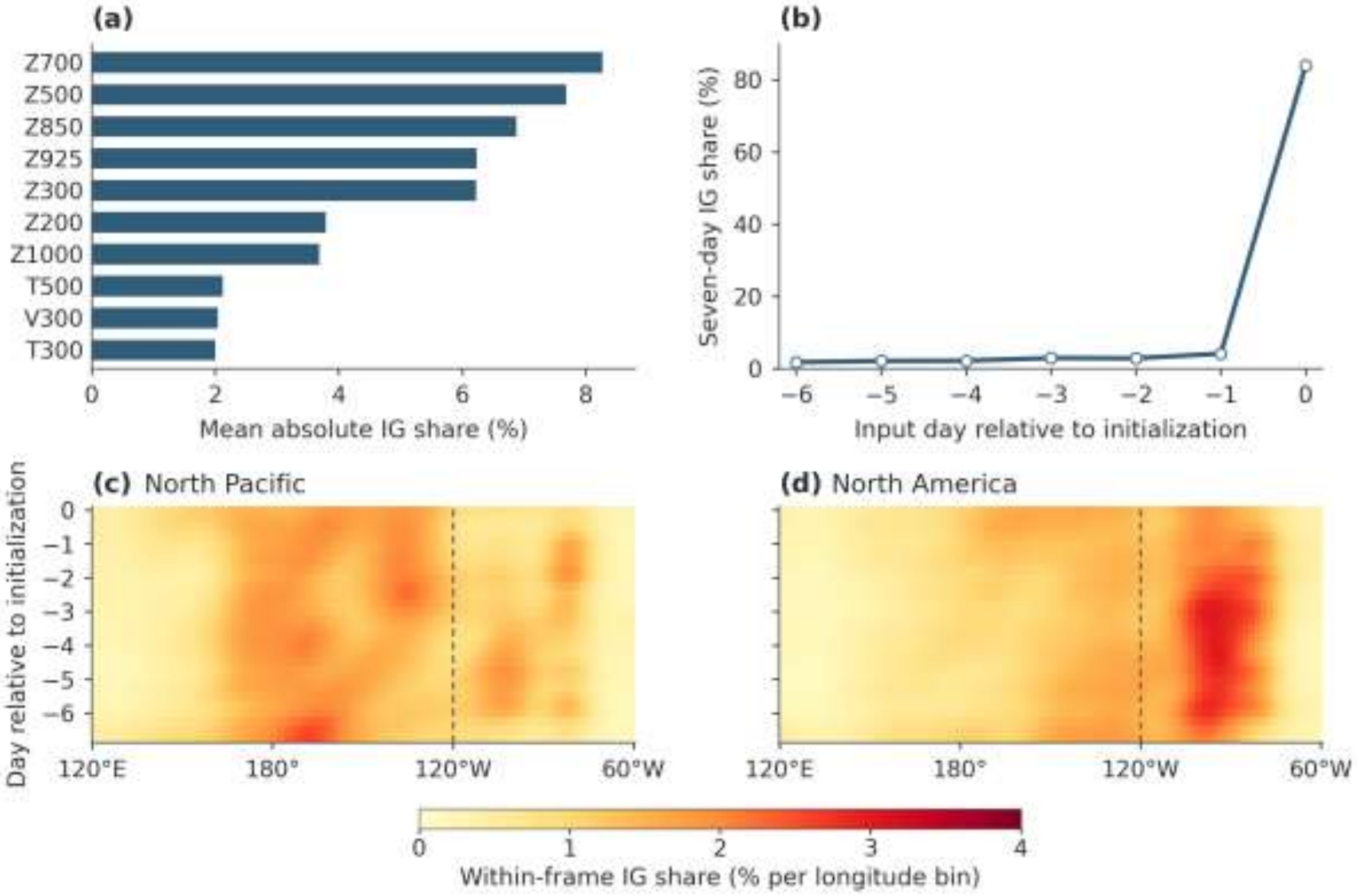

**Figure 3. Atmospheric inputs contributing to the MCS corridor forecast.** Integrated gradients are computed for all well-predicted cases in the validation and test periods. (a) Leading pressure-level variables ranked by mean absolute integrated-gradient attribution for the track-centered mean corridor score. Percentages retain all input channels in the denominator. (b) Daily shares of absolute 500-hPa geopotential height attribution for the domain-mean 96-h corridor score. (c, d) Longitude-time distributions of the same attribution for the two groups characterized by predominantly North Pacific and North American attribution, respectively. Each time slice is normalized to 100% across longitude.

The attribution and masking results answer complementary questions. IG quantifies the contribution of individual atmospheric anomalies to the difference between a selected model output and its climatology-driven counterpart, whereas masking evaluates the forecast consequences of changing an entire segment of the input history. In a dynamical system, information about the phase propagation, amplitude tendency, and persistence of disturbances can be distributed across highly correlated successive states. The relatively small attribution share of earlier days is therefore compatible with the substantial decrease in forecast performance when the history is masked. Together, the results motivate examination of spatiotemporal circulation trajectories in addition to the circulation at initialization.

### 3.2 Two circulation precursor pathways to successful day-4 forecasts

Guided by the two geographical attribution patterns in Fig. 3, K-means with two clusters is applied to the circulation histories of the cases successfully predicted at the four-day effective horizon among the 780 sampled forecast windows, yielding Cluster 1 (C1) and Cluster 2 (C2).

Figure 4 shows the evolution of the ERA5 geopotential height anomalies relative to the 2000-2020 climatology, retaining both persistent circulation anomalies and their temporal evolution. In both clusters of successful day-4 forecasts, similar horizontal structures at 300- and 500- hPa suggest a vertically coherent mid- to upper-tropospheric wave pattern, yet the timing of western-trough/eastern-ridge (WTER) development over North America differs between the two clusters.

In C1, alternating height anomalies extend from the North Pacific to North America early in the input week. From day −2 to day 0, a negative height anomaly becomes established over western North America, with a positive anomaly farther east. The WTER pattern persists through day +4 despite changes in amplitude and position. C1 thus follows a “maintenance” pathway.

In C2, a pronounced sequence of alternating height anomalies evolves across the North Pacific during the input week. At initialization, the North American anomalies are nearly opposite to those in C1. Over the next four days, downstream development of the Pacific disturbances helps establish a similar WTER pattern. C2 thus follows a “propagation” pathway.

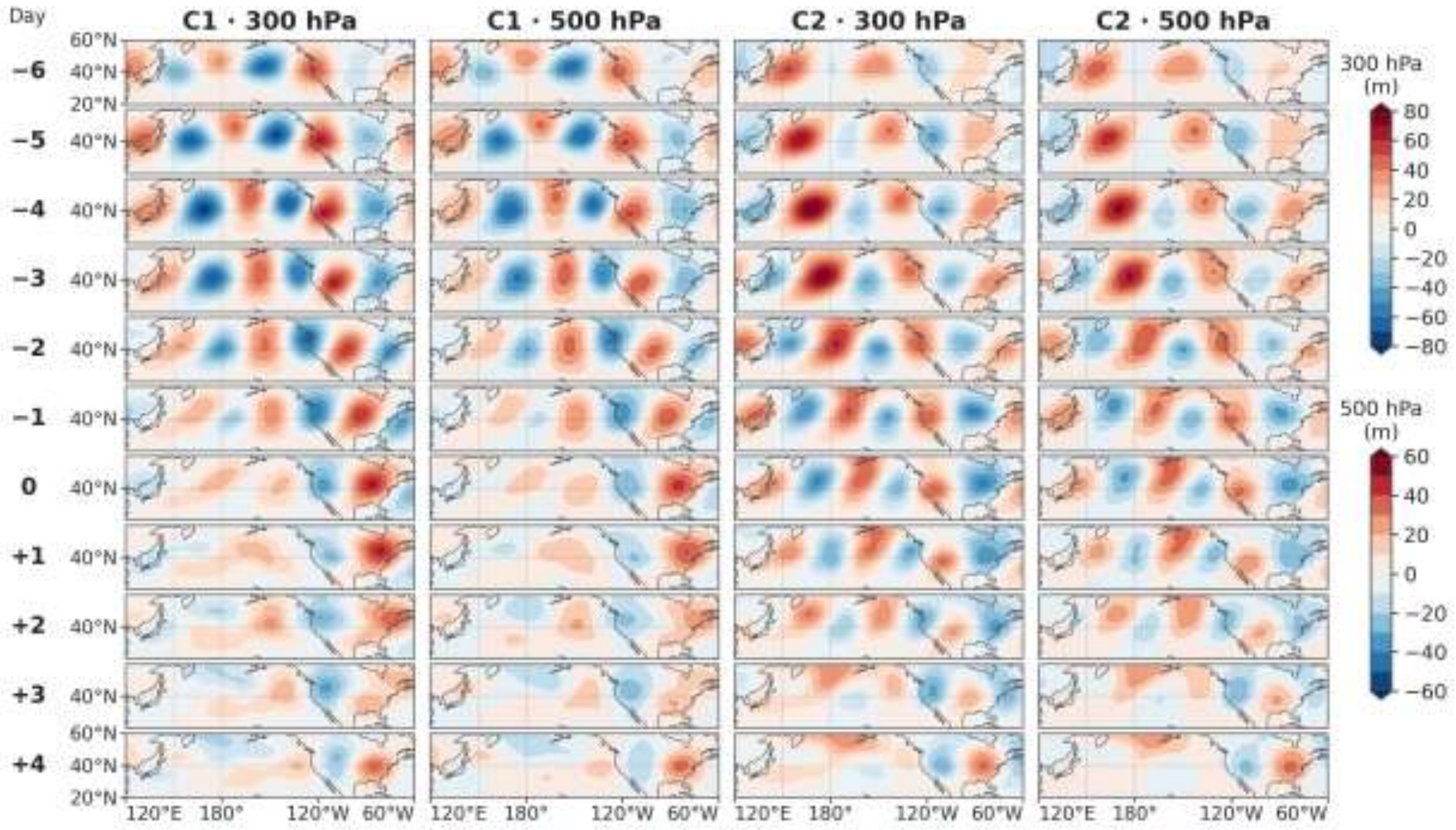

**Figure 4. Daily evolution of geopotential height anomalies in the two successful precursor groups.** Columns show composites of 300- and 500-hPa ERA5 geopotential height anomalies for C1 and C2, classified using their circulation histories ending at initialization. Shading shows anomalies relative to the 2000-2020 climatology (m). Each row is a 24-h mean of four six-hourly fields ending on the labeled day. Days −6 to 0 enter the classification; days +1 to +4 are subsequent ERA5 fields. Color scales are shared between classes at a given level but differ between levels.

The east-west contrast in 500-hPa height anomalies provides a compact measure of the development of the North American circulation (Fig. 5a). Using the same climatological reference as in Fig. 4, the eastern sector ($30^\circ - 50^\circ N, 95^\circ - 75^\circ W$) has higher anomalies than the western sector ($35^\circ - 55^\circ N, 130^\circ - 105^\circ W$) at initialization in C1, whereas the contrast is reversed in C2. The C1 contrast remains positive after initialization. In C2, the contrast changes sign near day +2 as the favorable circulation develops downstream. By day +4, both pathways exhibit a similar positive regional height contrast, consistent with the WTER pattern in Fig. 4.

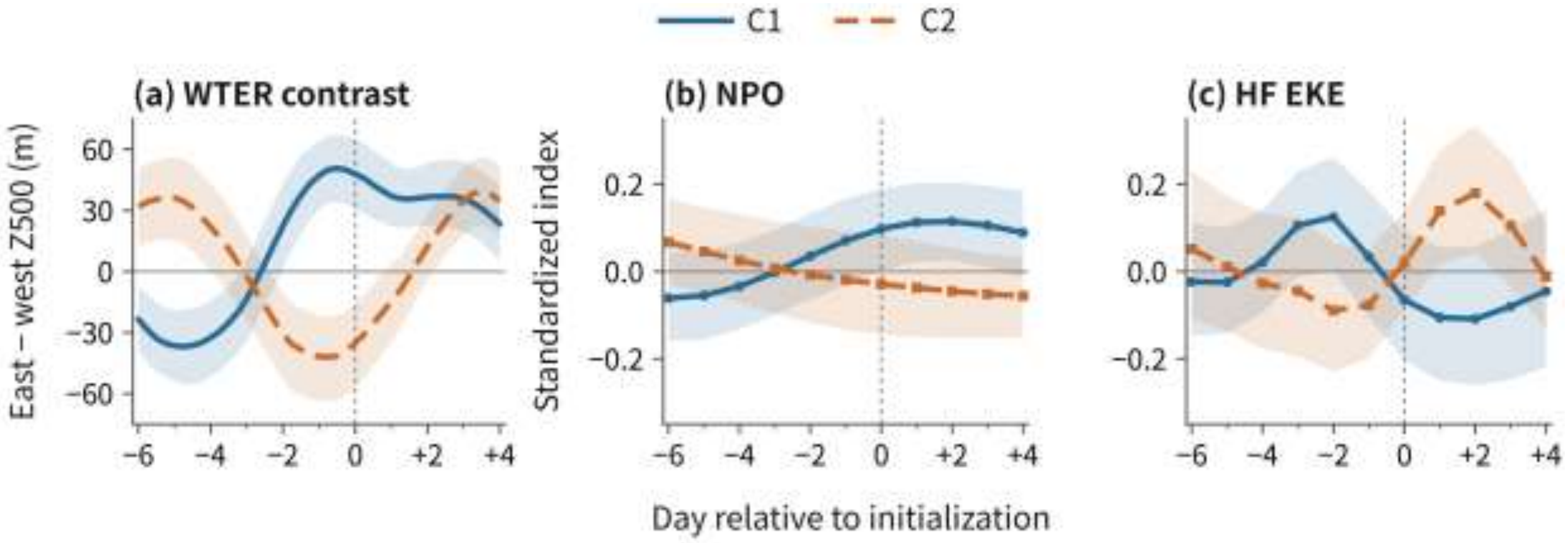

**Figure** 5**. Evolution of the North American trough-ridge contrast, NPO, and North Pacific HF EKE in the two successful precursor groups.** (a) Difference in ERA5 500-hPa geopotential height anomalies between the eastern ($30^{\circ} - 50^{\circ}N, 95^{\circ} - 75^{\circ}W$) and western ($35^{\circ} - 55^{\circ}N, 130^{\circ} - 105^{\circ}W$) sectors (east minus west; m). (b) Low-pass-filtered North Pacific Oscillation (NPO) index. (c) Standardized anomalies of daily high-frequency eddy kinetic energy (HF EKE) averaged over the North Pacific ($20^{\circ} - 70^{\circ}N, 150^{\circ}E - 125^{\circ}W$). Shading denotes the pointwise 95% confidence intervals. Day 0 marks forecast initialization.

The two pathways suggest different sources of predictive information. In C1, the target circulation (i.e., WTER) is already established at initialization, and successful forecasting is consistent with maintaining the favorable large-scale configuration. In C2, the initially unfavorable North American height contrast evolves into a favorable one, placing greater emphasis on anticipating the downstream development of the flow. These pathways suggest two complementary sources of predictability: the persistence of an established circulation anomaly and the downstream development of higher-frequency transient circulation anomaly. The preceding atmospheric history may be particularly informative about the second pathway because it describes upstream disturbance evolution. The North American and Pacific signatures of C1 and C2 are physically consistent with the geographical attribution contrast that motivated the two-cluster analysis (Fig. 3). The resulting circulation patterns provide a basis for dynamical diagnosis of both pathways.

### 3.3 Dynamical mechanisms of the maintenance and propagation pathways

Rossby-wave kinematics distinguish the phase motion of individual troughs and ridges from the propagation of wave energy (Chang, 1993; Wirth et al., 2018). For an idealized zonally propagating barotropic Rossby wave, the zonal phase and group velocities are $c_p = U - \beta/k^2$ and $c_g = U + \beta/k^2$, respectively, where $U$ is the background zonal wind, $\beta$ is the meridional gradient of planetary vorticity, and $k$ is the zonal wavenumber. These expressions assume negligible meridional wavenumber. Two representative zonal wavelengths at $40^{\circ}N$ show why this distinction is relevant to C1 and C2. For a wavelength of $75^{\circ}$ of longitude (about 6400 $km$), an 18 $m\ s^{-1}$ background westerly nearly offsets the intrinsic westward phase speed, allowing the ridges to remain quasi-stationary even as energy travels eastward. For a shorter wavelength of $42^{\circ}$ (about 3600 $km$) in a 10 $m\ s^{-1}$ westerly, the phase velocity is about 4 $m\ s^{-1}$, whereas the group velocity is about 16 $m\ s^{-1}$. These idealized estimates illustrate how a circulation pattern can persist in place or develop downstream through energy dispersion. Consistent with this distinction, the WTER pattern persists in C1 but develops downstream of the Pacific anomalies in C2 (Figs. 4 and 5a).

Different eddy processes help explain the evolution of the two pathways. Quasi-geostrophic (QG) tendency analysis suggests that in C1, passing synoptic disturbances reinforce the existing WTER pattern. From day −2 to day +4 over North America ($30^{\circ} - 55^{\circ}N$, $130^{\circ} - 80^{\circ}W$), the convergence of 2-8-day eddy vorticity fluxes reinforces the low-frequency 300-hPa relative-vorticity anomaly more strongly in C1 than in C2 (figures not shown). The net change in low-frequency enstrophy in C1 is small. Together, these features are consistent with synoptic (high-frequency) eddy feedback sustaining an established low-frequency anomaly (Lau & Holopainen, 1984).

In C2, downstream energy dispersion and subsequent local amplification help establish the western North American trough. During the first two forecast days, convergence of the 300-hPa ageostrophic geopotential flux supplies energy to the eastern Pacific and western North America ($35^{\circ} - 55^{\circ}N$, $150^{\circ} - 110^{\circ}W$) in both groups. The groups differ more clearly during days +1 to +3: 500-hPa baroclinic conversion increases from 0.222 to 0.324 $mW\ kg^{-1}$ in C2 (45.9%) but decreases from 0.308 to 0.240 $mW\ kg^{-1}$ in C1 (22.1%). The sequence of upstream energy dispersion followed by stronger local baroclinic conversion in C2 is characteristic of downstream development (Chang, 1993). The contrasts in synoptic eddy forcing and local energetics indicate that maintenance of an existing anomaly is more prominent in C1, while energy redistribution followed by local growth is more prominent in C2. Both pathways involve energy conversion and dispersion of eddies of individual scales, and also interactions between high- and low-frequency eddies, so the processes need not be mutually exclusive (e.g., Jiang et al., 2013).

The indices of NPO and North Pacific HF EKE are used to assess the presence of a low-frequency versus high-frequency eddy regime over the North Pacific, placing the two pathways in a broader context of transient eddy dynamics active over the ocean basin. As shown in Fig. 5b, from day −6 to day 0, the NPO index rises in C1 (+0.029 standard deviations per day) and decreases in C2 (−0.016). The C1-C2 slope difference is +0.045 standard deviations per day (Fig. 5b). From day −1 to day +2, the standardized North Pacific HF EKE anomaly falls from +0.033 to −0.109 in C1 and rises from −0.077 to +0.179 in C2 (Fig. 5c). In C1, the decline in HF EKE and the positive NPO trend suggest a gradual transition from a high-frequency eddy regime to a low-frequency eddy regime. In C2, the increase in HF EKE and the negative NPO trend suggest the opposite transition.

The diagnostics presented above place the two precursor pathways within a common multiscale framework of transient eddy dynamics. On one hand, the low-frequency eddies responsible for modes of variability such as the NPO organize where high-frequency transient (storm track) disturbances propagate and interact with the planetary-scale flow, as demonstrated by the rise of HF EKE in C2 following a generally declining NPO. On the other hand, the high-frequency eddy forcing helps initiate and maintain low-frequency disturbances, as in C1 where the NPO index peaks a few days after the maximum intensity of HF EKE is reached on Day

-2. Both routes, representing different phases of eddy-eddy interactions active over the North Pacific can lead to a synoptic setting that supports southwesterly flow aloft, low-level moisture transport associated with the GPLLJ, and ascent ahead of the western trough.

### 3.4 Rapid local environmental evolution and day-4 forecast failures

The WTER pattern describes a favorable large-scale environment, but a similar circulation history can also precede an unsuccessful forecast. After screening out cases resembling either successful pathway, 72 misses and 201 false alarms remain. Neither residual group exhibits a stable common precursor pattern in the separate clustering analysis, motivating a focus on local environmental evolution in ERA5 (Fig. 6). Moisture-flux convergence and transport at 850 hPa, ascent at 500 hPa, and CAPE are composited at −24, −6, and 0 h relative to each case’s reference time. For misses, the reference is the earliest retained observed track time and position; for false alarms, it is the time of maximum forecast corridor area on day 4 and the corresponding forecast location.

In residual misses, moisture convergence increases near the observed MCS genesis, and 500-hPa ascent strengthens sharply in the final six hours (Fig. 6). The northward component of 850-hPa moisture flux in the 300-km neighborhood nearly doubles between −24 and 0 h, from 19.6 to 38.7 $g\ kg^{-1}\ m\ s^{-1}$. Previous work has shown that springtime MCSs can develop under weak direct upper-tropospheric forcing, with local frontal lifting and low-level moisture convergence contributing to the MCS initiation (e.g., You & Deng, 2023). In the absence of a strong common large-scale precursor, the late development of favorable local conditions may be particularly important for determining whether MCS activity occurs.

Residual false alarms exhibit the opposite local evolution. At the forecast locations, the corresponding northward moisture flux decreases from 27.3 to 15.5 $g\ kg^{-1}\ m\ s^{-1}$, moisture convergence gives way to weak divergence, and ascent weakens (Fig. 6). An initially favorable local environment therefore becomes less supportive of organized convection. Although both successful pathways converge on a positive east-west height contrast by day 4 (Fig. 5a), some misses and false alarms also have antecedent circulation histories resembling these pathways, as described above. The presence of a recognizable circulation precursor alone therefore does not ensure successful prediction of MCS activity. The contrasting local environmental changes in the residual groups motivate a comparison of the intensification and decay of QG ascent diagnosed consistently from the forecast and ERA5 circulation fields.

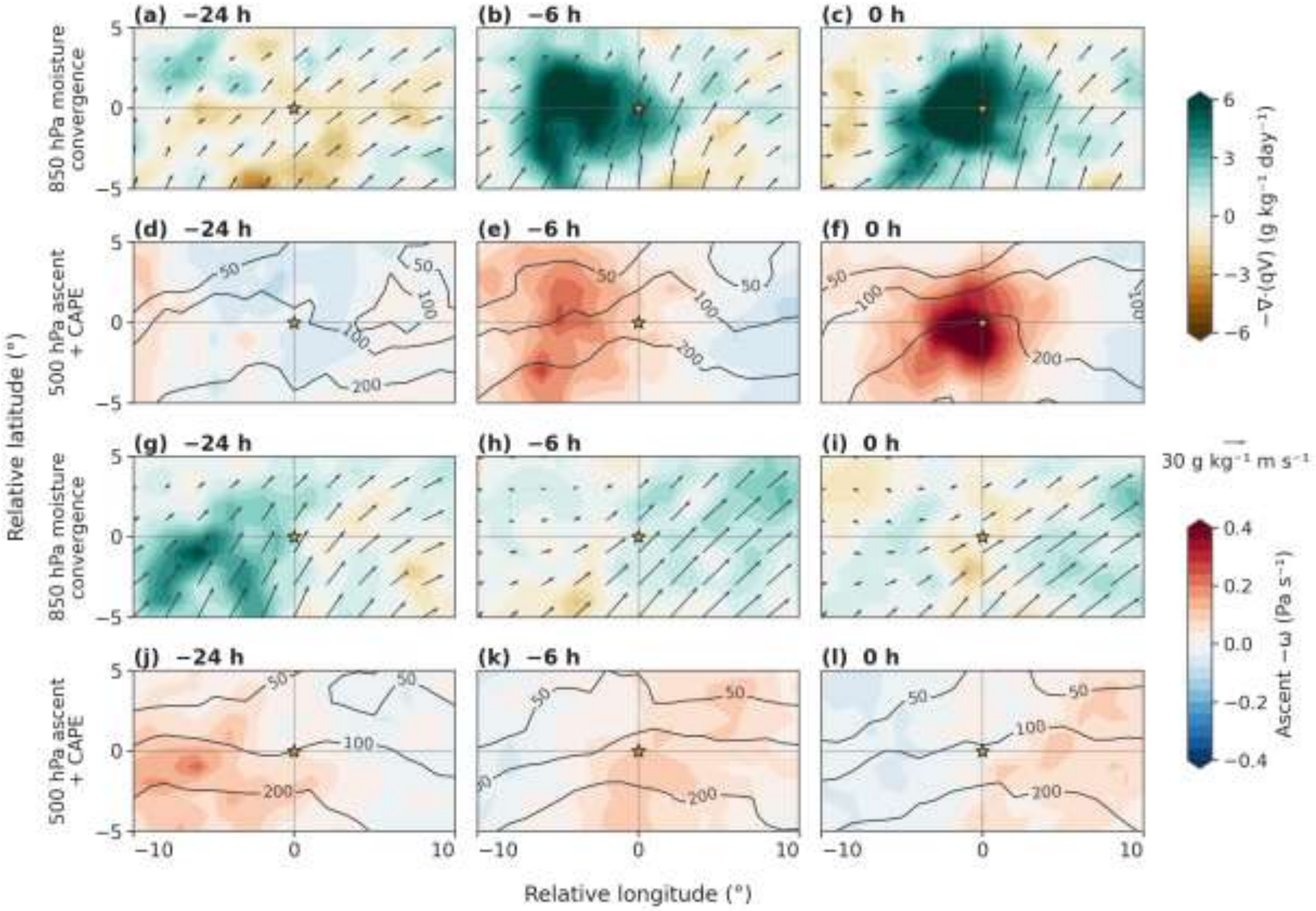

**Figure** 6**. Local environments of residual misses and false alarms.** The upper two rows show 72 misses; the lower two show 201 false alarms. Columns show ERA5 at −24, −6, and 0 h relative to the earliest retained observed track time for misses or the predicted day-4 corridor-area maximum for false alarms. Rows 1 and 3 show 850-hPa moisture-flux convergence (shading) and horizontal moisture flux (arrows); rows 2 and 4 show 500-hPa ascent (positive upward; shading) and convective available potential energy (contours, J $kg^{-1}$). Stars mark the observed or forecast reference position. All quantities are derived from ERA5 and shown as full fields, with 500-hPa pressure vertical velocity taken directly from the reanalysis.

To examine whether the model captures the large-scale balanced component of the contrasting vertical-motion evolution, 500-hPa pressure velocity is diagnosed from the multilevel ERA5 and Stage 1 forecast geopotential height fields using the same QG omega equation. Figures 7a-7d compare the resulting ascent for C1, C2, misses, and false alarms. At the observed locations of misses, day-4 mean 500-hPa ascent is 0.188 $Pa\ s^{-1}$ in the ERA5-based QG diagnosis but only 0.036 $Pa\ s^{-1}$ in the forecast-based QG diagnosis, approximately 81% lower than the ERA5-based value. The forecast-derived QG ascent captures the direction of the late intensification but substantially underestimates its magnitude. At false-alarm locations, the ERA5-derived QG vertical motion indicates weak subsidence on average, while the forecast-derived QG ascent remains weakly positive despite some weakening. The differences have opposite signs in the two categories, indicating weaker changes in the balanced vertical motion diagnosed from the forecast circulation.

The forecast-derived QG ascent is also weaker than the ERA5-derived QG ascent in both successful precursor groups, but remains stronger than in misses. These results indicate that an organized large-scale circulation signal can remain informative even when local ascent is underestimated. The contrasting forecast errors in misses and false alarms point to a common limitation in representing the rapid evolution of large-scale balanced ascent. Displacement or timing errors may also contribute to these differences.

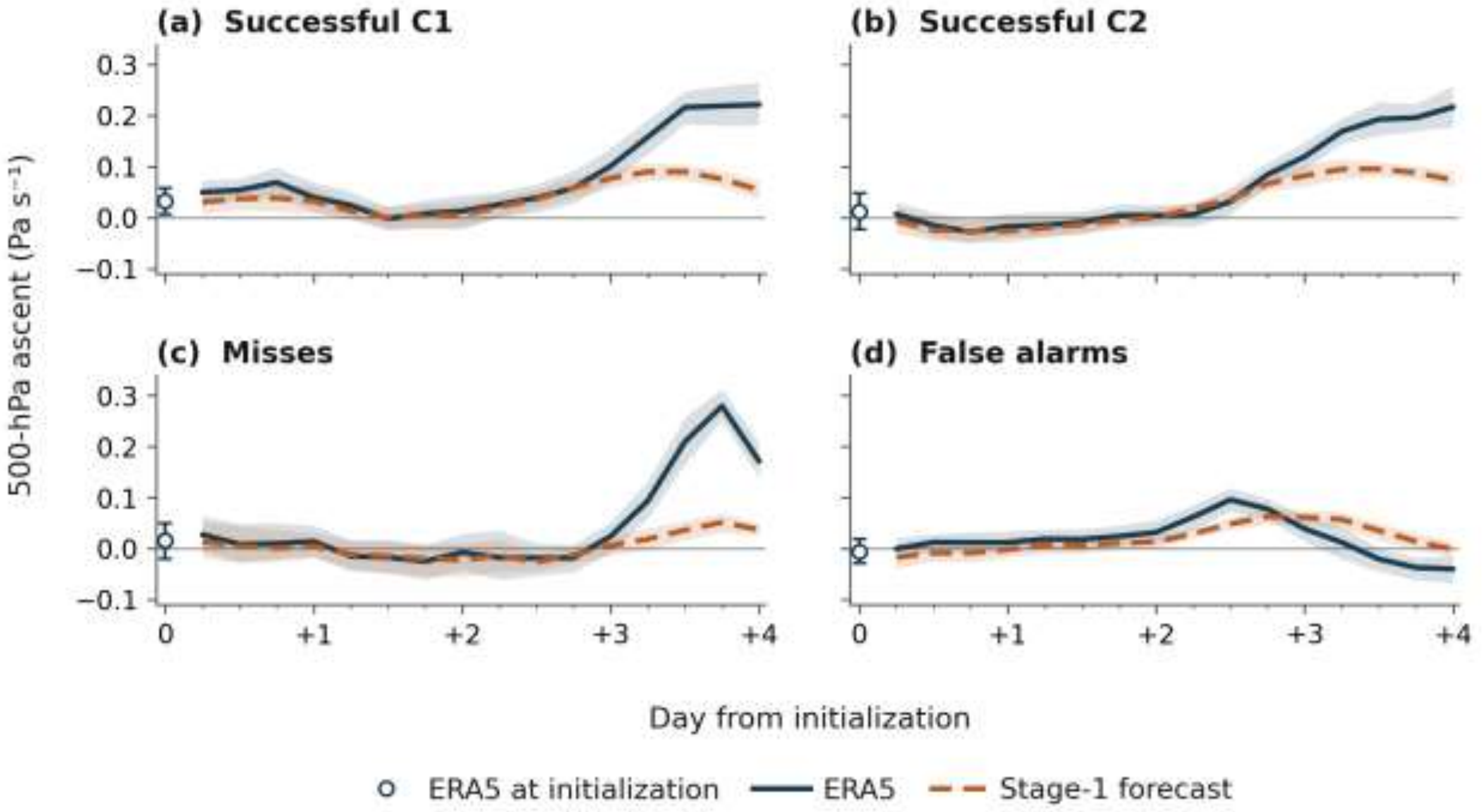

**Figure 7. Evolution of local 500-hPa QG ascent diagnosed from ERA5 and forecast geopotential height fields.** Panels show (a) successful C1, (b) successful C2, (c) misses, and (d) false alarms. Values are averaged over 300-km neighborhoods; positive values indicate ascent ($Pa\ s^{-1}$). Time is relative to forecast initialization. Open circles with error bars mark QG ascent diagnosed from ERA5 at initialization; solid and dashed lines show QG ascent diagnosed using the same method from ERA5 and Stage 1 forecast geopotential height fields, respectively, from +6 to +96 h. Shading denotes the pointwise 95% confidence intervals for each group.

## 4 Discussion and Conclusions

A forecast-centered analysis using a two-stage data-driven system reveals two large-scale circulation precursor pathways associated with successful prediction of springtime MCSs over the central and eastern US. The day-4 verification results support the choice of this lead for tracing and interpreting the antecedent circulation. Integrated-gradient attribution identifies the dominant role of geopotential height and two geographical concentrations of predictability attribution that guide the subsequent clustering. Input masking shows that earlier states add forecast value beyond the initialization state, highlighting the potential importance of propagation phase, persistence, and amplitude trends distributed across multiple atmospheric states for predicting downstream MCSs several days in advance.

The geopotential height anomaly composites and the east-west height contrast reveal two routes to a WTER pattern favorable for MCS genesis. In C1, the WTER pattern is established at initialization, and vorticity forcing from high-frequency synoptic eddies helps sustain the configuration. In C2, the initial east-west height contrast is reversed, but downstream wave-energy dispersion followed by enhanced local baroclinic conversion helps establish a similar WTER pattern. In C1, the NPO index rises and HF EKE declines around initialization, suggesting a transition from a high-frequency eddy regime to a low-frequency eddy regime over the North Pacific. In C2, the NPO index falls and HF EKE increases, suggesting the opposite transition as MCS initiation approaches. The two pathways therefore represent two distinct stages of multiscale transient eddy interactions over the North Pacific and North America in boreal spring. The persistence of an established WTER pattern and the downstream development of a new one can provide complementary sources of medium-range predictive information for MCSs. In both pathways, the WTER pattern can support an envelope of large-scale ascent, southerly moisture transport associated with the GPLLJ, and the subsequent moisture convergence conducive to MCS development.

This forecast-centered interpretation complements previous genesis-centered classifications of springtime MCS environments (Song et al., 2019; You & Deng, 2023). Those studies show that multiple synoptic patterns can favor MCS initiation and that local processes constrain the location of genesis within broad ascent envelopes. The forecast-centered analysis here links antecedent circulation histories to forecast outcomes at the empirically determined effective forecast horizon. Two events with comparable favorable large-scale environments on day 4 may have substantially different antecedent histories. Their successful forecasts illustrate the complementary roles of circulation persistence and downstream development in providing medium-range predictive information. Since these pathways are identified from successful cases, their ability to discriminate future MCS occurrence independently remains to be evaluated.

The residual forecast failure analysis identifies a complementary limitation. Neither residual group exhibits a stable common large-scale precursor under the clustering framework, but their observed local environments evolve in opposite directions: moisture convergence and ascent intensify shortly before missed events, whereas convergence weakens and ascent decays at false-alarm locations. The broader error groups also exhibit underestimated rapid changes in forecast-derived QG ascent. This limitation may reflect smoothing of the forecast circulation (Bonavita, 2024; Selz & Craig, 2023). Inadequate coverage of relevant physical mechanisms in the training data may also contribute (M. Mu et al., 2026). The representation of intense small-scale and diabatic vertical motions may require models with finer spatial and temporal resolution. Future work will investigate their roles in MCS development and predictability using such models.

The distinction between regional guidance and local storm development has practical implications. Several days ahead, forecasters can look for an established WTER pattern or for upstream disturbances capable of producing one. As the target day approaches, changes in moisture supply, instability, and ascent help determine where organized convection is likely to develop. An accurate forecast of the regional circulation can therefore provide useful guidance even when the timing and location of individual MCSs remain uncertain.

More broadly, this study demonstrates how a data-driven model can support scientific discovery when forecast verification is integrated with explainable AI and physical diagnostics. Attribution identifies the circulation features associated with the forecast output, intervention assesses the value of the observed history, clustering reveals coherent evolution pathways, and dynamical analysis interprets their physical origins. The framework is potentially transferable to other high-impact phenomena linked to upstream circulation evolution, as illustrated by the downstream modulation of North Pacific atmospheric rivers by East Asian cold surges (Jiang & Deng, 2011). Applying the framework to such phenomena could help identify when the large-scale flow offers several days of advance guidance and which local processes require monitoring as the event approaches. Further extensions could combine precursor identification with physics-informed ensembles to quantify uncertainty in precursor evolution (Ji, Qin, et al., 2025; Qin et al., 2026). Learned parameterizations of rapidly evolving processes (Ji, Mu, et al., 2025) and targeted assimilation (Niu et al., 2025) offer complementary avenues for improving the representation of processes and initial conditions that shape the evolution of high-impact events.

## Acknowledgments

This study was supported in part by the National Natural Science Foundation of China under Grants 42635009, 42405147, U2542212, U2542211, and 42450163.

## Open Research

The ERA5 reanalysis data (Hersbach et al., 2023) used in this study are publicly available from the Copernicus Climate Change Service (C3S) Climate Data Store (CDS), including hourly pressure-level data (https://doi.org/10.24381/cds.bd0915c6), and hourly single-level data, (https://doi.org/10.24381/cds.adbb2d47). These products are distributed under the Creative Commons Attribution 4.0 International license. The satellite infrared brightness temperatures used to identify and track MCSs are available from NASA's Goddard Earth Sciences Data and Information Services Center (GES DISC) as the NCEP/CPC L3 Half Hourly 4km Global ($60^{\circ}S - 60^{\circ}N$) Merged IR V1 product (GPM_MERGIR) (J. Janowiak et al., 2017) (https://doi.org/10.5067/P4HZB9N27EKU). The infrared product originates from NOAA/NCEP/CPC and is distributed under the Creative Commons Attribution 4.0 International license. The related results and dataset can be accessed in https://doi.org/10.5281/zenodo.25687179.

## Conflict of Interest Disclosure

The authors declare there are no conflicts of interest for this manuscript.